\documentclass[twocolumn]{openjournal}
\usepackage{newtxtext,newtxmath}
\usepackage[T1]{fontenc}
\DeclareRobustCommand{\VAN}[3]{#2}
\let\VANthebibliography\thebibliography
\def\thebibliography{\DeclareRobustCommand{\VAN}[3]{##3}\VANthebibliography}
\usepackage{graphicx}
\usepackage{amsmath}
\usepackage{url}
\usepackage[pdfpagelabels=false]{hyperref}
\hypersetup{colorlinks=true,linkcolor=blue,citecolor=blue,filecolor=blue,urlcolor=blue,}
\newcommand{\umu}{\mu}

\newcommand{\src}{RUBIES-EGS-9809}
\newcommand{\kms}{\,km\,s$^{-1}$}
\newcommand{\ergs}{\,erg\,s$^{-1}$}
\newcommand{\cgs}{\,erg\,s$^{-1}$\,cm$^{-2}$}
\newcommand{\Msun}{\,M$_\odot$}
\newcommand{\Lsun}{\,L$_\odot$}
\newcommand{\muJy}{\,$\umu$Jy}
\newcommand{\um}{\,\micron}
\newcommand{\Ha}{H$\alpha$}
\newcommand{\Hb}{H$\beta$}
\newcommand{\oiii}{[O\,{\sc iii}]}
\newcommand{\nii}{[N\,{\sc ii}]}
\newcommand{\jwst}{\textit{JWST}}
\newcommand{\hst}{\textit{HST}}
\newcommand{\spitzer}{\textit{Spitzer}}
\newcommand{\chandra}{\textit{Chandra}}
\newcommand{\herschel}{\textit{Herschel}}

\begin{document}

\title{\src\ revisited: radio, submillimetre and X-ray constraints on a dust-obscured quasar at $\lowercase{z}=5.7$}
\shorttitle{RUBIES-EGS-9809 revisited}

\author{Subrata Ashe}
\thanks{E-mail: sashe@meta.com}
\affiliation{Applied Labs, Meta, 1 Meta Way, Menlo Park, CA 94025, USA}
\shortauthors{S. Ashe}

\begin{abstract}
\src\ is a dust-obscured broad-line AGN at $z=5.70$ that has been interpreted as a quenching candidate.
We re-examine it with previously unused archival data.
Its SCUBA-2 counterpart has $S_{850}=2.30\pm0.26$\,mJy, about five times the value adopted previously; if the dust is heated by stars, the star-formation rate is $\approx300$--1000\Msun\,yr$^{-1}$.
Narrow \Ha\ in an archival NIRCam slitless spectrum, fitted jointly with G395M \Hb, limits star formation seen through $A_V\leq4.1$\,mag to $<270$\Msun\,yr$^{-1}$, or to $\lesssim830$\Msun\,yr$^{-1}$ for wider extractions or other broad-line profiles.
A LOFAR 144-MHz counterpart gives a 144\,MHz--1.4\,GHz spectral index of $-0.6$ to $-0.8$, and the radio luminosity is 2.4--56 times the nominal star-formation expectation.
\spitzer\ photometry with \jwst\ priors gives $223\pm5$\muJy\ at 24\um, i.e.\ $\nu L_\nu(3.5\,\umu{\rm m})\approx10^{46}$\ergs\ from hot dust.
After correction for the fitted absorption, its faint \chandra\ counterpart is about five times weaker than expected from its mid-infrared and bolometric luminosities, as for Compton-thick obscuration, although the deficit is below $2\sigma$.
The slitless spectrum independently recovers the \Ha\ complex but not the broad-line width, so the black-hole mass remains uncertain by about 1\,dex.
The higher far-infrared luminosity is consistent with vigorous obscured star formation if stars dominate the dust heating, which would weaken the case for quenching.
\end{abstract}


\maketitle

\section{Introduction}
\label{sec:intro}

Spectroscopy with \jwst\ \citep{gardner2023} has revealed a large population of faint broad-line AGN at $z\gtrsim4$ \citep[e.g.][]{kocevski2023,harikane2023,maiolino2024,matthee2024,greene2024}.
Many of them are compact `little red dots' \citep[LRDs; e.g.][]{matthee2024,greene2024,kocevski2025} that are weak or undetected in X-rays \citep{ananna2024,yue2024,maiolino2025} and in the radio \citep{mazzolari2025,perger2025,mazzolari2026}, lack the hot-dust emission of classical quasars \citep{perezgonzalez2024,williams2024,setton2025}, and may be black holes embedded in dense gas \citep{degraaff2025cliff,inayoshi2025,ji2025,naidu2025}, whose masses are uncertain if electron scattering broadens the lines \citep{rusakov2026}.
Classical dust-obscured quasars should also exist at these redshifts \citep[e.g.][]{fujimoto2022,endsley2023,lyu2024}, and broad-line sources with independent radio, X-ray and mid-infrared AGN tracers can identify them.

\src\ (also CAPERS-EGS-27615) is a compact, extremely red source at $z=5.70$ in the Extended Groth Strip (EGS), targeted by RUBIES \citep{degraaff2025rubies}.
It appears among extremely red \Ha\ emitters \citep{setton2025red}, as an LRD without a broad-line classification because \Ha\ lies in the detector gap of its G395M spectrum \citep{barro2026}, as a likely broad-line AGN \citep{chworowsky2026}, and as a Na\,{\sc i}\,D absorber whose X-ray and submillimetre detections suggest an AGN with a dusty starburst \citep{sapori2026}.
In a detailed study, \citet{deugenio2026} found a broad-line AGN host with a spatially resolved stellar Balmer break, $A_V\gtrsim3$\,mag, hot and cold dust, Compton-thick X-ray emission, Na\,{\sc i} absorption and an ionized outflow, and estimated $M_\star\approx10^{10.7}$\Msun, $L_{\rm bol}\approx4\times10^{46}$\ergs\ and $\log(M_{\rm BH}/{\rm M}_\odot)\approx8.1$.
They interpreted the galaxy as a quenching candidate in which AGN feedback acts during the dust-obscured phase.

Here we add archival data and analyses that were not used in that work: the LOFAR 144-MHz counterpart, the deeper SCUBA-2 photometry of the EGS, \spitzer\ photometry deblended with \jwst\ priors, \chandra\ spectral fitting and a NIRCam slitless spectrum of \Ha.
They change the obscured star-formation rate and the hot-dust and X-ray luminosities, and show that the broad-line width, and hence the black-hole mass, is model dependent.
We adopt the \citet{planck2020} cosmology (luminosity distance 55.56\,Gpc at $z=5.70$; $1''=6.0$\,kpc) and AB magnitudes.

\section{Data}
\label{sec:data}

\src\ lies at RA\,=\,$14^{\rm h}20^{\rm m}04\fs15$, Dec.\,=\,$+52^\circ52'48\farcs6$ (J2000).

\textit{NIRSpec.}
The source was observed with the NIRSpec \citep{jakobsen2022} micro-shutter assembly by RUBIES \citep[GO 4233;][]{degraaff2025rubies}, with PRISM/CLEAR and G395M/F290LP (2.8\,ks each; 2024 March 20), and by CAPERS \citep[GO 6368;][]{dickinson2024capers}, with PRISM/CLEAR (17.1\,ks; 2025 June 10).
We use the version-4 spectra of the DAWN \jwst\ Archive (DJA), reduced with \textsc{msaexp} \citep{brammer2023msaexp,heintz2025,degraaff2025rubies,brammervalentino2025,valentino2025}, and we scale the prism spectra to the NIRCam F444W total flux with synthetic photometry (factors of 0.96 and 1.39 for RUBIES and CAPERS); prism line fluxes below are on this scale.
Near \Hb, we scale G395M to the prism by $1.2\pm0.3$ (from the continuum and \oiii\ of both prism spectra); at longer wavelengths its continuum falls below that of the prism spectrum taken through the same shutter in the same visit.
We found \src\ among 163 broad-line candidates from our own screen of DJA prism spectra, which we cross-matched with radio, X-ray and mid-infrared catalogues.
NIRCam \citep{rieke2023} photometry is from the DJA catalogue of the EGS (\textsc{grizli}; \citealt{brammer2023grizli,valentino2023}); F356W images from CEERS \citep{finkelstein2025}, DDT 2750 \citep{arrabalharo2023}, BEACON (GO 3990; \citealt{morishita2025}) and GO 8410 (2022 December to 2026 May) test variability.

\textit{NIRCam slitless spectroscopy.}
The pure-parallel SAPPHIRES programme \citep[GO 6434;][]{sun2025} obtained three F444W/GRISMR exposures (2835\,s each) with NIRCam module A on 2025 April 19.
\src\ lies $\approx15''$ beyond the edge of the detector, but its first-order spectrum at $\lambda>4.17$\um\ falls on it, and \Ha\ is detected in each exposure within 0.4 pixel of the trace predicted by the dispersion model of the \jwst\ pipeline \citep[version 3.0.0, context \texttt{jwst\_1584.pmap};][]{bushouse2026}; no other slitless exposure with a footprint within $60''$ of the source records the spectrum.
We use 4.20--4.49\um\ (rest-frame 6270--6700\,\AA), as detector artefacts dominate at longer wavelengths; the continuum ($\approx1.0$\muJy) lies 17--21 per cent below that of the prism spectra.

\textit{Other data.}
We use the \spitzer\ Enhanced Imaging Products (SEIP) IRAC mosaics \citep{fazio2004}, the FIDEL MIPS 24-\micron\ mosaic \citep{rieke2004,dickinson2007fidel}, \herschel/SPIRE data from HerMES \citep{oliver2012}, the SCUBA-2 catalogues of the S2CLS wide survey \citep{geach2017} and of the deeper EGS map \citep{zavala2017}, the AEGIS20 VLA 1.4-GHz catalogue \citep{ivison2007aegis20} and the LoTSS-DR2 and DR3 144-MHz catalogues \citep{vanhaarlem2013,shimwell2022,shimwell2026}; no \jwst/MIRI image covers the source.
\chandra/ACIS-I observed the field for AEGIS-X and AEGIS-XD \citep{laird2009,nandra2015}.
The source falls on an ACIS-I chip in 39 ObsIDs (1.17\,Ms; 2005 April to 2008 September; listed in the Data Availability section), at off-axis angles of 6.4--9.2$'$.
We used CIAO 4.18 and CALDB 4.12.4 \citep{fruscione2006}.

\section{Results}
\label{sec:results}

\begin{figure*}
\centering
\includegraphics[width=0.80\textwidth]{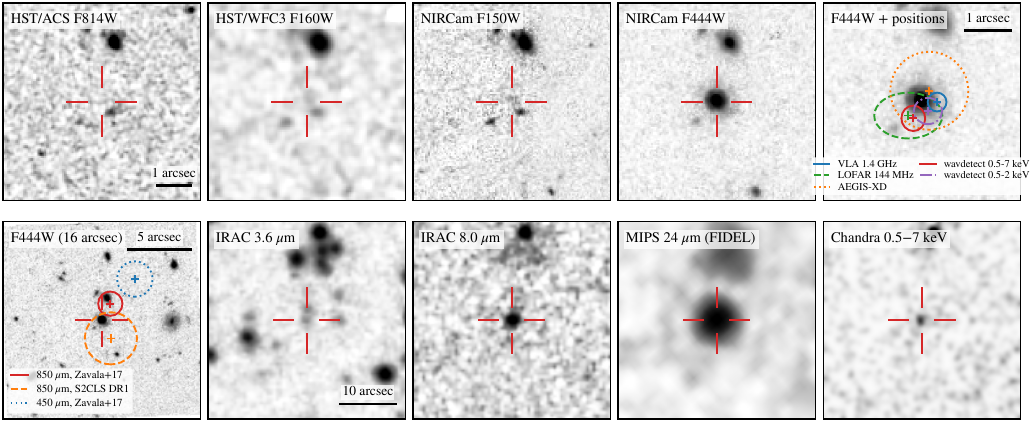}
\caption{Images of \src\ (north up, east left).
Top row: $6''\times6''$ \hst\ and NIRCam images, and a $4.4''\times4.4''$ F444W image with the 1$\sigma$ positional uncertainties of the VLA 1.4-GHz and LOFAR 144-MHz sources, the AEGIS-XD X-ray source, and the X-ray sources found by \textsc{wavdetect} in our merged \chandra\ images.
Bottom row: a $16''\times16''$ F444W image with the SCUBA-2 850- and 450-\micron\ positions (circles of radius $0.6\,\mathrm{FWHM}/(\mathrm{S/N})$, with the raw S/N), and $36''\times36''$ \spitzer\ IRAC, FIDEL MIPS 24-\micron\ and merged \chandra\ 0.5--7\,keV images (smoothed with a Gaussian of $\sigma=0.5''$).
The source is not detected by \hst\ at $\lambda<1.2$\um\ (rest-frame $<1800$\,\AA) and dominates the field at $\lambda\geq8$\um.}
\label{fig:images}
\par\smallskip\noindent{\footnotesize Alt text: Ten image panels. The target is invisible in the Hubble optical image and bright at 4.4 microns, where radio and X-ray position ellipses overlap it; the 850- and 450-micron positions lie 1.5 and 4.3 arcseconds away.}
\end{figure*}

\subsection{The broad \texorpdfstring{H$\alpha$}{Halpha} line and its width}
\label{sec:blr}

At prism resolution ($R\approx300$ at 4.4\um), a broad \Ha\ component could be mimicked by blending with \nii\ or by an outflow in the narrow-line region (NLR).
G395M does not cover \Ha, which falls in the detector gap, but it shows the weak \oiii\ doublet entirely in a component with $\sigma=866\pm165$\kms, blueshifted by $276\pm234$\kms\ from narrow \Hb\ at $z=5.6947\pm0.0026$.
We fitted Gaussian lines convolved with an empirical prism line-spread function (LSF) and compared models with the Bayesian information criterion \citep[BIC;][]{schwarz1978} (Table~\ref{tab:blr}).
Without a broad component, the fits fail for a single NLR component of any width ($\chi^2=351$ and 913 for 61 pixels), and the broad component is still preferred, for LSF widths scaled by $\pm15$ per cent, when the NLR has a core and an outflow constrained by the \oiii\ kinematics ($\sigma_{\rm o}\leq1200$\kms) and free \nii/\Ha.
A joint fit of the three spectra prefers it in all variants; without it, the outflow needs $\sigma_{\rm o}\approx1550$--1590\kms, which the G395M \oiii\ profile disfavours ($\Delta\chi^2=13$--28 for that spectrum).
Applied to 145 DJA prism spectra at $5.45<z<5.95$ with S/N(\Ha)\,$>30$ and no broad-line flag in our screen, the core-plus-outflow model never gives $\Delta{\rm BIC}>7.2$, whereas the two spectra of \src\ rank third and sixth among all 182.
The broad component is therefore robust, as \citet{deugenio2026} found, but its width depends on the NLR model: FWHM\,$\approx3300$--4500\kms\ for a single NLR component and 7600--9700\kms\ for a core plus outflow.
\citet{deugenio2026} fitted the RUBIES spectra with two broad Gaussians (FWHM 1200 and 3800\kms; combined FWHM\,$=1500^{+200}_{-100}$\kms), or 2800\kms\ with an \Ha\ outflow.

\begin{table}
\centering
\caption{Tests of the broad \Ha\ component. Top: prism and G395M fits; $\Delta$BIC\,=\,BIC(no BLR)\,$-$\,BIC(BLR), so positive values favour a broad-line region. Bottom: fits of the slitless spectrum (299 pixels) with the core-plus-outflow NLR and a broad \Ha\ profile of fixed shape but free flux and centroid $v_{\rm b}$ (relative to the narrow lines); without a broad component, $\chi^2=253.0$. $F_{\rm b}$ in $10^{-17}$\cgs.}
\label{tab:blr}
\setlength{\tabcolsep}{2.4pt}
\begin{tabular}{llccc}
\hline
NLR model & Spectra & $\Delta$BIC & FWHM$_{\rm b}$ & $F_{\rm b}$ \\
 & & & (km\,s$^{-1}$) & \\
\hline
Single & RUBIES & 209--212 & 3260 & 4.3 \\
 & CAPERS & 775--777 & 4520 & 2.6 \\
Core + outflow & RUBIES & 31--34 & 9000--9700 & 1.9 \\
 & CAPERS & 96--112 & 7600 & 1.5 \\
Joint fit$^{a}$ & all three & 34--188 & 8100--8600 & 1.4--1.5 \\
\hline
Broad profile & & $\chi^2$ & $v_{\rm b}$ & $F_{\rm b}$ \\
(km\,s$^{-1}$) & & & (km\,s$^{-1}$) & \\
\hline
1500 & & 235.1 & $+674$ & 3.1 \\
1200 + 3800$^{b}$ & & 236.1 & $+633$ & 4.4 \\
3260 & & 237.3 & $-1298$ & 1.4 \\
4520 & & 236.1 & $-307$ & 2.6 \\
7600 & & 238.9 & $+143$ & 4.0 \\
9120 & & 240.6 & $+461$ & 5.2 \\
\hline
\multicolumn{5}{l}{\parbox{0.95\columnwidth}{\footnotesize $^{a}$Five variants: formal or rescaled uncertainties, $\sigma_{\rm o}\leq1200$ or 2000\kms, with or without broad \Hb. $^{b}$Two-Gaussian profile of \citet{deugenio2026} (flux ratio 0.43:0.57).}}\\
\end{tabular}
\end{table}

\begin{figure}
\includegraphics[width=0.92\columnwidth]{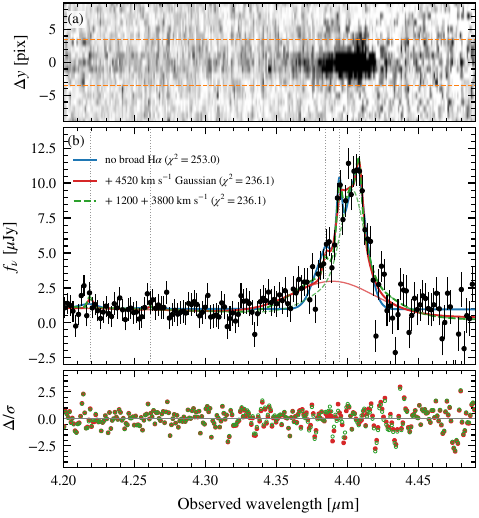}
\caption{SAPPHIRES NIRCam F444W/GRISMR spectrum of \src\ (three exposures, 8.5\,ks), recorded although the source lies $15''$ outside the detector.
(a) Rectified two-dimensional spectrum (mean of the three exposures; $+\Delta y$ points south); dashed lines mark the extraction box.
(b) Extracted spectrum (binned by two pixels) with the core-plus-outflow NLR model without a broad component (blue) and with two broad \Ha\ profiles of free flux and centroid: a 4520-\kms\ Gaussian (red) and the 1200\,+\,3800-\kms\ profile of \citet{deugenio2026} (green, dashed); thin lines show the broad components above the continuum.
Dotted lines mark [O\,{\sc i}], \nii\ and \Ha\ at $z=5.694$.
Bottom: residuals of the two broad-line models in units of the uncertainty.}
\label{fig:grism}
\par\smallskip\noindent{\footnotesize Alt text: Spectra from 4.20 to 4.49 microns with an emission complex near 4.40 microns, and the extraction box marked on the two-dimensional spectrum; two models with very different broad hydrogen-alpha profiles fit it equally well.}
\end{figure}

The slitless spectrum (Fig.~\ref{fig:grism}; nominal $R\approx1500$) resolves the \Ha+\nii\ complex.
Its line flux (65--100 per cent of the prism values) and narrow-line redshift ($z=5.693$--5.696) agree with the NIRSpec data.
We fitted it with the same NLR models (Gaussian LSF with $\sigma=115$\kms; narrow \nii\,$\lambda6583$/\Ha\,$\leq3$) plus broad \Ha\ profiles of fixed shape but free flux and centroid (Table~\ref{tab:blr}).
With the core-plus-outflow NLR, a broad component lowers $\chi^2$ by 12--18 for two extra parameters, and without one \nii/\Ha\ rises to the imposed limit; but profiles from a 1500-\kms\ Gaussian, through the two-Gaussian profile of \citet{deugenio2026}, to a 9100-\kms\ Gaussian all fit within $\Delta\chi^2=5.4$ of one another (a single-component NLR favours the narrowest profiles, but only at its parameter limits); the fitted centroid of their profile, $+633$\kms, is close to their own, $\approx600$\kms\ above our narrow-line redshift.
The slitless spectrum therefore confirms the \Ha\ complex with an independent instrument but does not constrain the broad-line width.

The faint emission at $\Delta y\approx+4$ pixels in Fig.~\ref{fig:grism}(a), $0.25''$ (1.5\,kpc) to the south, lies outside the 7-pixel ($0.44''$) box from which we extracted the spectrum.
It is marginal: over the \Ha+\nii\ complex, the rows at $\Delta y=+4$ and $+5$ contain 5--6 per cent of the flux in the box in the mean of the three exposures (2--3$\sigma$, from two of them; the third shows none) and exceed the rows on the opposite side of the trace by $\approx2\sigma$, with the same spectral centroid as the box.
Boxes of 9 and 11 pixels, or one extended to $\Delta y=+5$ only, give the same conclusions (a broad component lowers $\chi^2$ by 13--17) but move the fitted centroid of the \citet{deugenio2026} profile from $+633$ to $\approx-1700$\kms, so the slitless data do not constrain the centroid either.
The RUBIES slit is aligned with the slitless cross-dispersion direction to $4^\circ$.
In its two-dimensional spectra, the continuum-subtracted line flux $0.2$--$0.3''$ south of the trace, as a fraction of that in the central three rows, is $-17\pm26$ to $+20\pm27$ per cent, depending on the continuum windows, for \oiii\,$\lambda\lambda4959,5007$ in G395M including the outflow wings, $14\pm24$ per cent for \Hb, $-37$ to $-9$ per cent ($\pm22$--56) for [O\,{\sc ii}] in the prism whether or not the continuum windows cross the Balmer break, and $-0.5\pm8.0$ and $9.7\pm1.2$ per cent for the prism \Hb+\oiii\ blend and for \Ha+\nii, the lines of the slitless feature.
The corresponding fractions for the continuum are 37--56, 48, 23--41, 25 and 13 per cent, so none of the lines shows a significant southern excess over the continuum.
In the NIRCam images, F444W, which contains \Ha, likewise appears no more extended than F410M, which does not, although this check is only qualitative because the images are not PSF-matched and are compared after scaling to the colour of the core.
The \oiii, \Hb\ and [O\,{\sc ii}] fractions are too uncertain to exclude a counterpart as faint as the slitless feature, however, and the slitlet samples only a $0.2''$-wide strip running north--south through the source.
The marginal slitless feature thus does not establish a spatially offset outflow, although the data do not rule one out.

With the calibration of \citet{greene2005}, our prism solutions give $M_{\rm BH}=(1.0$--$6.3)\times10^{8}$\Msun, or $10^{8.6}$--$10^{9.4}$\Msun\ after correcting the line for the $A_{\rm H\alpha}=2.9$\,mag of the illustrative SED fit (Section~\ref{sec:mir}; the calibration of \citealt{reines2015} gives 0.13--0.15\,dex more), whereas the profile of \citet{deugenio2026} gives $\log(M_{\rm BH}/{\rm M}_\odot)=8.1\pm0.7$ with their extinction correction. $M_{\rm BH}$ is thus uncertain by about 1\,dex, before the $\approx0.4$--0.5\,dex systematic uncertainty of single-epoch estimators and a possible electron-scattering contribution to the line wings \citep{rusakov2026}.

\subsection{Hot dust and bolometric luminosity}
\label{sec:mir}

The IRAC and MIPS images are confused, so we used \jwst\ priors: for IRAC we fitted PSF-convolved F444W images of the prior sources within $45''$ to the data within $12''$, and for MIPS 24\um\ an empirical point-source PSF (from 37 isolated sources) at 21 prior positions within $12''$ (F444W\,$>0.05$\muJy) over a $25''$ radius, each with a background term. A neighbour $0.86''$ away, with $\approx1.5$ per cent of the F444W flux, is included with the target.
The IRAC 3.6- and 4.5-\micron\ fluxes ($0.52\pm0.03$ and $1.60\pm0.06$\muJy) reproduce the NIRCam F356W and F444W photometry, and all included priors within $6''$ fit to zero flux at 24\um, where the target has $223\pm5$\muJy\ ($4.81\pm0.36$ and $10.41\pm0.38$\muJy\ at 5.8 and 8.0\um; all with a further 10 per cent calibration and modelling uncertainty).
\citet{deugenio2026} used $140\pm14$\muJy, close to the flux inside a $6''$-radius aperture (149\muJy), which contains 63 per cent of the PSF; the aperture-corrected flux, $\approx235$\muJy, agrees with ours to within 5 per cent.
At $z=5.70$, 24\um\ samples rest-frame 3.5\um, where $\nu L_\nu=1.0\times10^{46}$\ergs\ ($2.7\times10^{12}$\Lsun).
Stars would need $M_\star\gtrsim10^{12}$\Msun, and dust heated by star formation emits little at 3--4\um, whereas this alone is comparable to the far-infrared $L_{\rm IR}$ (Section~\ref{sec:fir}): it is AGN-heated hot dust.

\begin{figure}
\includegraphics[width=0.92\columnwidth]{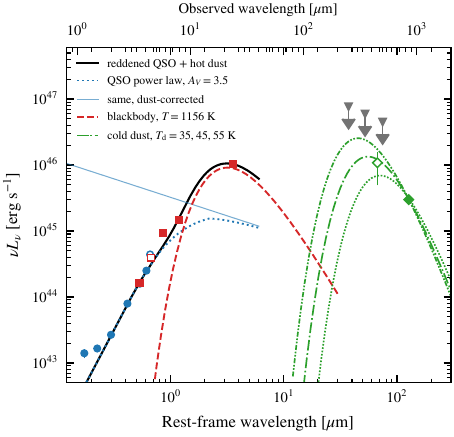}
\caption{Rest-frame SED of \src.
Circles: NIRCam; squares: \spitzer\ (\jwst-prior photometry); open symbols: bands containing \Ha; triangles: $3\sigma$ confusion limits of SPIRE; diamonds: SCUBA-2 850\um\ (filled) and the 450-\micron\ source $4.3''$ away (open).
The black line is the illustrative model: a quasar power law reddened by $A_V=3.5$\,mag (dotted; thin line: dust-corrected) plus a 1160-K blackbody (dashed).
Green lines are optically thin modified blackbodies ($\beta=1.8$; $T_{\rm d}=35$, 45 and 55\,K) normalised to the 850-\micron\ flux density.}
\label{fig:sed}
\par\smallskip\noindent{\footnotesize Alt text: Luminosity against rest-frame wavelength: a reddened quasar plus a hot blackbody match the steeply rising near-infrared points, and cold-dust curves pass through the 850-micron point.}
\end{figure}

A quasar power law ($f_\nu\propto\nu^{-0.44}$) reddened with the \citet{calzetti2000} law plus one blackbody, fitted to the bands without strong lines, gives $A_V=3.5\pm0.3$\,mag and $T=1160\pm130$\,K (Fig.~\ref{fig:sed}; $\chi^2=12.7$ for 2 degrees of freedom, so the model is only illustrative).
The dust-corrected $\nu L_\nu(5100\,\text{\AA})=4.7\times10^{45}$\ergs\ (2.9--$7.8\times10^{45}$\ergs\ for $A_V=3$--4\,mag) and a bolometric correction of 9.26 \citep{richards2006,shen2011} give $L_{\rm bol}=4.4\times10^{46}$\ergs\ (2.7--$7.2\times10^{46}$\ergs), in agreement with the broad-\Ha\ estimate of \citet{deugenio2026}; we adopt $L_{\rm bol}\approx4\times10^{46}$\ergs\ within a factor of $\approx2$, of which the hot dust carries 28 per cent.
The red rest-frame ultraviolet ($\beta_{\rm UV}=0.2$) lies above the model and may be scattered or host light; the source is resolved in F277W (intrinsic FWHM\,$\approx0.2''$, $\approx1.3$\,kpc) but not in F410M and F444W.

\subsection{Submillimetre emission and star formation}
\label{sec:fir}

\citet{zavala2017} detected an 850-\micron\ source (850.023) at S/N\,$=9.0$, $1.5''$ from \src, with $2.30\pm0.26$\,mJy (deboosted $2.31\pm0.36$\,mJy; Fig.~\ref{fig:images}).
It is EGS.0113 in the shallower S2CLS catalogue ($4.83\pm1.16$\,mJy; deboosted $3.4\pm1.2$\,mJy; \citealt{geach2017}), and a 450-\micron\ source ($4.4^{+2.0}_{-2.4}$\,mJy) lies $4.3''$ away.
The 850-\micron\ positional uncertainty is $\approx1$--$1.4''$ [$0.6\,{\rm FWHM}/({\rm S/N})$ with the raw or deboosted S/N; \citealt{ivison2007shades}], and an unrelated source with $S_{850}\geq2.2$\,mJy ($\approx1700$\,deg$^{-2}$) falls within $1.5''$ with a probability of $9\times10^{-4}$.
\src\ is the most likely counterpart: it dominates at 24\um, and the SPIRE non-detection is expected for $z>4$ (the models below predict 0.4--8\,mJy at 250--500\um, below the $3\sigma$ confusion limits of 17--20\,mJy; \citealt{nguyen2010}); if the 450-\micron\ source is associated, its low 450/850-\micron\ ratio ($\approx2$) also points to high redshift.
\citet{deugenio2026} adopted $0.48\pm0.12$\,mJy for EGS.0113, a tenth of both the catalogue flux density and its uncertainty; an uncertainty of 0.12\,mJy is far below the instrumental noise of the S2CLS EGS map at the catalogued positions (0.85--1.6\,mJy), so the catalogue value applies.

If stars heat the dust, optically thin modified blackbodies ($\beta=1.8$; illustrative $T_{\rm d}=35$, 45 or 55\,K), corrected for the cosmic microwave background \citep{dacunha2013}, give $L_{\rm IR}(8$--$1000\,\umu{\rm m})=1.9$, 3.7 or $7.1\times10^{12}$\Lsun\ and star-formation rates of 280, 560 or 1060\Msun\,yr$^{-1}$ \citep{kennicutt2012}.
These rates are an order of magnitude above the `few $\times10$\Msun\,yr$^{-1}$' that \citet{deugenio2026} inferred from 0.48\,mJy, and comparable to the peak of the star-formation history in their SED fits.

\begin{figure}

\includegraphics[width=0.92\columnwidth]{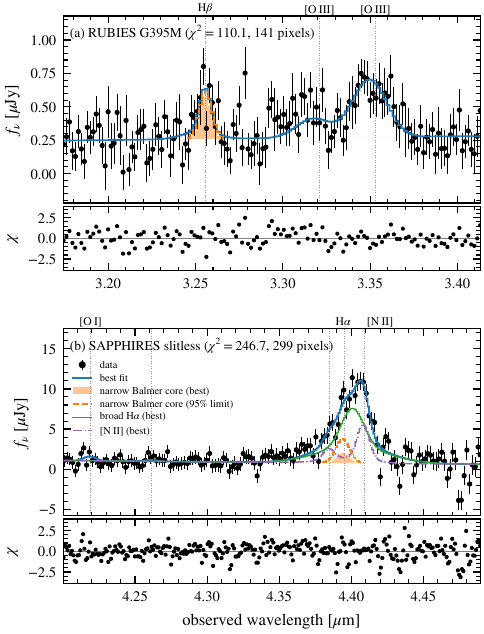}
\caption{Joint fit of (a) the G395M \Hb--\oiii\ complex and (b) the slitless \Ha\ complex (binned by two pixels for display), with shared narrow-core and outflow kinematics and the broad \Ha\ profile from \citet{deugenio2026}.
Blue: best fit; orange shading: its narrow-core Balmer lines; orange dashed: the narrow-core Balmer lines of the fit at the one-sided 95 per cent upper limit on the observed core \Ha\ flux ($7.0\times10^{-18}$\cgs, or 14\Msun\,yr$^{-1}$), which has \Ha/\Hb\,$=6.1$ ($A_V=2.6$\,mag); green: broad \Ha\ of the best fit; purple dash-dotted: its \nii\ doublet (core and outflow).
Fluxes are on each spectrum's own scale, before cross-calibration.
Dotted lines mark the lines at the narrow-core redshift, $z=5.695$.
Lower panels: residuals of the best fit in units of the uncertainty.}
\label{fig:sfr}
\par\smallskip\noindent{\footnotesize Alt text: Two spectra, one with hydrogen-beta and the oxygen doublet and one with the hydrogen-alpha complex, with the joint model; the narrow hydrogen lines are weak compared with the broad hydrogen-alpha line, the nitrogen doublet and the oxygen lines.}
\end{figure}

\begin{figure*}
\centering
\includegraphics[width=0.60\textwidth]{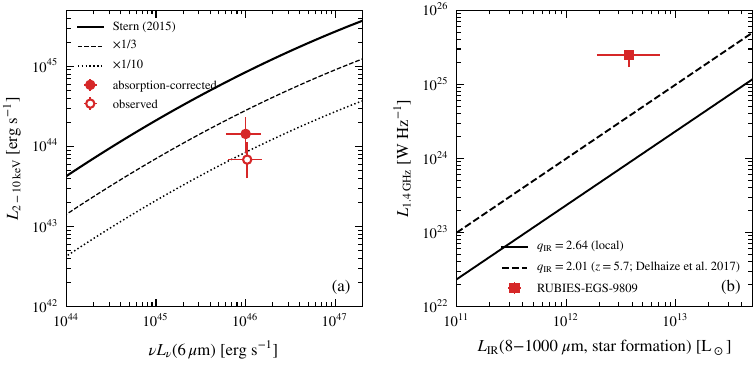}
\caption{(a) Rest-frame 2--10\,keV luminosity against $\nu L_\nu(6\,\umu{\rm m})$.
The solid line is the relation of \citet{stern2015}; dashed and dotted lines are 1/3 and 1/10 of it.
Open and filled symbols are the observed and absorption-corrected luminosities of \src, with 68 per cent intervals; the horizontal bar spans the adopted range of $\nu L_\nu(6\,\umu{\rm m})$ (Section~\ref{sec:xray}).
(b) Rest-frame 1.4-GHz luminosity against the star-forming infrared luminosity, with the radio--infrared correlation for $q_{\rm IR}=2.64$ (local) and 2.01 (extrapolated to $z=5.7$).
\src\ is shown for $T_{\rm d}=35$--55\,K (horizontal bar) and $\alpha=-0.6$ to $-0.8$ (vertical bar).}
\label{fig:diag}
\par\smallskip\noindent{\footnotesize Alt text: Left: the target's X-ray luminosity lies below the relation expected from its 6-micron luminosity. Right: its radio luminosity lies above both radio--infrared correlations.}
\end{figure*}

We also fitted the G395M \Hb--\oiii\ and slitless \Ha\ complexes jointly, with common narrow-core ($\sigma_{\rm c}\leq500$\kms) and outflow kinematics, the broad \Ha\ profile of \citet{deugenio2026}, core and outflow components of the \nii\,$\lambda\lambda6548,6583$ and [O\,{\sc i}]\,$\lambda\lambda6300,6364$ doublets (with fixed flux ratios $F_{6583}/F_{6548}=3.05$ and $F_{6300}/F_{6364}=3.13$, and with \nii\,$\lambda6583$/\Ha\,$\leq3$ for the summed core and outflow fluxes), a slitless-to-prism scale of $1.23\pm0.12$, and core Balmer lines parametrised by the intrinsic \Ha\ flux and $A_V\geq0$ (\Ha/\Hb\,$=2.86$; \citealt{calzetti2000} law; Fig.~\ref{fig:sfr}).
The observed core \Ha\ flux, $2.6^{+2.4}_{-1.1}\times10^{-18}$\cgs, gives 5 (3--10)\Msun\,yr$^{-1}$ \citep{kennicutt2012} without dust correction and $<14$\Msun\,yr$^{-1}$ at 95 per cent (profile likelihood).
Narrow \Hb\ is detected at only $1.8\sigma$, so $A_V$ is not bounded from above; for $A_V\leq4.1$\,mag, the soft upper bound of the attenuation prior of \citet{deugenio2026}, the dust-corrected rate in this fiducial fit is $<270$\Msun\,yr$^{-1}$ (140--300\Msun\,yr$^{-1}$ under other assumptions).
\nii\ is the strongest narrow line in the complex (Fig.~\ref{fig:sfr}b): the best fit reaches the limit, \nii\,$\lambda6583$/\Ha\,$=3$ (3.2 for the core and 2.6 for the outflow), but without it (\nii/\Ha\,$\approx6$) $\chi^2$ decreases by only 0.2 and these limits change by less than 4 per cent.
Broad Gaussians of 3300--9100\kms, which fit worse ($\Delta\chi^2=4.5$--6.5), raise the two limits to $\approx70$--75 and 640--830\Msun\,yr$^{-1}$, and shared kinematics fit worse than separate ones ($\Delta\chi^2=12$ for three parameters).
Extraction boxes that include the emission at $\Delta y\approx+4$ pixels (Section~\ref{sec:blr}) favour a stronger narrow core and a weaker broad component and raise the limits to 35--42 and 740--830\Msun\,yr$^{-1}$, whereas a box extended by two rows on the opposite side gives 15 and 300\Msun\,yr$^{-1}$.
These limits cover only star formation seen through $A_V\lesssim4$\,mag and depend strongly on the extraction and line decomposition, so they do not establish that most of the infrared-inferred star formation lies behind $A_V>4$\,mag: the limits from boxes that include this emission or from other broad-line profiles (\mbox{640--830}\Msun\,yr$^{-1}$) exceed the rates for $T_{\rm d}=35$ and 45\,K, and even the fiducial limit is close to the 35-K rate.

\subsection{Radio emission}
\label{sec:radio}

The AEGIS20 source EGS20 J142004.19+525248.5 ($99\pm13$\muJy), which \citet{deugenio2026} also identified, lies $0.34''$ ($1.6\sigma$) from \src. Even for 2000 sources\,deg$^{-2}$ above 99\muJy, three times the AEGIS20 density above 130\muJy\ \citep{ivison2007aegis20}, a chance coincidence has a probability of only $6\times10^{-5}$ ($\lesssim0.01$ over our 163 candidates), and the neighbours $0.87''$ and $1.84''$ away are $3.1\sigma$ and $9\sigma$ from the VLA position.
At 144\,MHz, the LoTSS-DR2 source ILTJ142004.12+525248.2, whose association with \src\ has not been reported before, lies $0.42''$ away, with a total flux density of $0.61\pm0.16$\,mJy and a peak of $0.37\pm0.07$\,mJy\,beam$^{-1}$ (unresolved in the $6''$ beam).
The 144\,MHz--1.4\,GHz spectral index ($S_\nu\propto\nu^{\alpha}$) is $\alpha=-0.80\pm0.13$ with the total and $-0.58\pm0.10$ with the peak flux density, typical of optically thin synchrotron emission; the rest-frame $L_{1.4}=(1.7$--$2.5)\times10^{25}$\,W\,Hz$^{-1}$.
LoTSS-DR3 \citep{shimwell2026} gives $0.63\pm0.12$\,mJy and $0.47\pm0.06$\,mJy\,beam$^{-1}$ ($\alpha=-0.81\pm0.10$ and $-0.68\pm0.08$); we keep the DR2 range, whose flatter index is more conservative.

With $q_{\rm IR}=\log[L_{\rm IR}/(3.75\times10^{12}\,{\rm W})]-\log[L_{1.4}/({\rm W\,Hz^{-1}})]$ and the star-forming $L_{\rm IR}$ above, $q_{\rm IR}=0.9$--1.6, compared with 2.64 for local star-forming galaxies \citep{bell2003} and 2.01 if the evolution of \citet{delhaize2017} is extrapolated to $z=5.7$ (Fig.~\ref{fig:diag}b).
The radio luminosity thus exceeds the star-formation expectation by a factor of 10--56 for the local and 2.4--13 for the evolving relation (7--29 for $T_{\rm d}=45$\,K and $\alpha=-0.8$).
The minimum, combining the most conservative assumptions, is only 0.38\,dex, comparable to the 0.34-dex dispersion of the correlation \citep{delhaize2017}, whereas the fiducial excess is 0.8--1.5\,dex: most of the radio emission is probably powered by the AGN, as \citet{deugenio2026} concluded, although by a smaller margin than their star-formation rate implied.
The radio loudness $R=L_\nu(5\,{\rm GHz})/L_\nu(4400\,\text{\AA})$ \citep{kellermann1989} is $\approx700$--800 with the observed optical luminosity but $\approx11$--12 (6--20 for $A_V=3$--4\,mag) with the dust-corrected one, close to the radio-loud boundary ($R=10$).

\subsection{X-ray emission}
\label{sec:xray}

\src\ is AEGIS-XD source 551 \citep{nandra2015}, $0.29''$ away, detected in the full band only (156 counts over a background of 96.5; $F_{0.5-10\,\rm keV}=1.14^{+0.27}_{-0.25}\times10^{-15}$\cgs).
\textsc{wavdetect} on our merged, exposure-corrected images of all 39 ObsIDs (threshold $10^{-6}$) recovers it $0.42''$ and $0.25''$ from \src\ in the 0.5--7 and 0.5--2\,keV bands ($52.7\pm13.6$ and $25.6\pm7.5$ net counts).
For \textsc{srcflux} aperture photometry we scaled the local background by exposure rather than by area, because near the source the background count density follows the exposure map (area scaling gives 7.5 per cent less background in the source apertures).
We excluded seven ObsIDs (9456, 9457, 9730, 9733, 9878, 9879 and 9881) in which the aperture straddles a chip edge.
In the other 32 ObsIDs (866\,ks) we find 147 counts in 0.5--7\,keV against 114.8 expected, i.e.\ $32\pm12$ net counts and a Poisson false-alarm probability of $2.2\times10^{-3}$ ($2.9\sigma$, treating the background as known; $3.3\sigma$ for the 29 ObsIDs at off-axis angles below $8'$; $3.7\sigma$ with area scaling).
For $\Gamma=1.4$ and Galactic absorption, $F_{0.5-7\,\rm keV}=(6.0\pm2.3)\times10^{-16}$\cgs, consistent with AEGIS-XD.

A \textsc{sherpa} \citep{freeman2001} fit of the combined spectrum (W-statistic; \citealt{wachter1979}) with Galactic absorption ($N_{\rm H}=9.5\times10^{19}$\,cm$^{-2}$; \citealt{hi4pi2016}) gives $\Gamma_{\rm eff}=1.2^{+0.7}_{-0.5}$ over rest-frame 3.4--47\,keV, consistent with the $\Gamma\approx1.8$--1.9 of unabsorbed AGN ($\Gamma=1.8$ lies within the 68 per cent interval).
For $\Gamma=1.8$ and an absorber at $z=5.70$, $N_{\rm H}=2.2^{+3.7}_{-2.2}\times10^{23}$\,cm$^{-2}$ (68 per cent; $<9.0\times10^{23}$\,cm$^{-2}$ at 90 per cent).
The rest-frame 2--10\,keV luminosity is $(5$--$7)\times10^{43}$\ergs\ as observed (68 per cent intervals extending to 3--$12\times10^{43}$\ergs) and $1.4\,(0.8$--$2.3)\times10^{44}$\ergs\ after correction for this absorption (68 per cent profile likelihood).
The \citet{stern2015} relation predicts $(0.6$--$1.1)\times10^{45}$\ergs\ for $\nu L_\nu(6\,\umu{\rm m})=(0.6$--$1.5)\times10^{46}$\ergs\ (6-to-3.5-\micron\ luminosity ratios from 0.6, that of the 1160-K blackbody, to 1.5), and the $K_{\rm X}(L_{\rm bol})$ correction of \citet{duras2020} predicts $\approx7\times10^{44}$\ergs: the best-fitting absorption-corrected luminosity is about five times lower (3--13 times over its 68 per cent interval; Fig.~\ref{fig:diag}a). Relative to the \citet{duras2020} relation, this 0.7-dex deficit is less than twice the combined uncertainty of the fit, the 0.27-dex scatter of the relation and the factor-of-two uncertainty in $L_{\rm bol}$.
Such weakness would be typical of Compton-thick AGN, for which an absorbed power law underestimates both the column density and the intrinsic luminosity, but intrinsic X-ray weakness \citep[e.g.][]{maiolino2025}, or no deficit at all, cannot be excluded with $\approx30$ net counts.
\citet{deugenio2026} derived $(2.3$--$3.8)\times10^{44}$\ergs\ from the catalogue flux for $\Gamma=1.9$ and concluded that the source is not X-ray weak; our best-fitting luminosities are lower.

\section{Discussion}
\label{sec:disc}

\subsection{The nature of the source and its host}
\label{sec:nature}

Four AGN diagnostics, from six facilities, are positive for \src: broad Balmer emission in two prism spectra taken 15 months apart, consistent with the slitless spectrum; hot-dust emission; a radio excess, detected by two arrays; and an X-ray counterpart ($L_{\rm X}\approx6\times10^{43}$\ergs), if anything weaker than expected.
The narrow lines are weak ($L_{\rm bol}/L_{[\rm O\,III]}\approx2.5$--$2.8\times10^{4}$, seven to eight times the type~1 mean; \citealt{heckman2004}), as expected if the NLR is extincted, although the narrow Balmer decrement depends on the decomposition (\Ha/\Hb\,$\approx3$--26), and individual F356W measurements over 3.4\,yr differ from the reference epoch by at most $2.2\sigma$, so no variability is detected.
\src\ is thus a luminous, obscured quasar that is possibly Compton-thick \citep{deugenio2026}; its closest known analogue is COS-87259 at $z=6.85$ \citep{endsley2023}, an obscured, radio-loud AGN in a dusty starburst.

The quenching interpretation of \citet{deugenio2026} rests on a declining recent star-formation history in their SED fits, supported by an obscured star-formation rate of a few $\times10$\Msun\,yr$^{-1}$ derived from $S_{850}=0.48$\,mJy.
The corrected flux density removes this far-infrared support: if stars heat the dust, the obscured rate is $\approx300$--1000\Msun\,yr$^{-1}$, consistent with the dusty starburst suggested qualitatively by \citet{sapori2026}; the fiducial SED model of \citet{deugenio2026}, which they note overpredicts the 850-\micron\ point by $4\sigma$, would instead fall below it.
The AGN could, however, power much of the cold dust, whose luminosity, $(0.7$--$2.7)\times10^{46}$\ergs, is below $L_{\rm bol}$, and the narrow-\Ha\ limit constrains only moderately obscured star formation (Section~\ref{sec:fir}); whether the star formation is declining therefore remains open.

Finally, although \src\ meets LRD colour criteria \citep{barro2026,anderson2026}, its red ultraviolet, luminous hot dust, radio emission (LRDs and other JWST broad-line AGN are radio-silent even in stacks; \citealt{mazzolari2025,perger2025,mazzolari2026}) and extended stellar Balmer break set it apart from LRDs, as \citet{deugenio2026} argued; it is better described as a conventional dusty quasar.

\section{Conclusions}
\label{sec:concl}

Archival data show that \src\ is a luminous, possibly Compton-thick quasar whose host is consistent with vigorous obscured star formation if stars heat its cold dust and whose black-hole mass ($\approx10^{8}$--$10^{9.4}$\Msun) remains model dependent. \Ha\ spectroscopy away from the G395M detector gap, an on-axis \chandra\ observation and NOEMA imaging of the dust and CO or [C\,{\sc i}] would test these conclusions.

\section*{Acknowledgements}

This work is based on observations made with the NASA/ESA/CSA \textit{James Webb Space Telescope} and the NASA/ESA \textit{Hubble Space Telescope}, obtained from the Mikulski Archive for Space Telescopes at the Space Telescope Science Institute, which is operated by the Association of Universities for Research in Astronomy, Inc., under NASA contract NAS 5-03127 for \jwst\ and NAS 5-26555 for \hst.
These observations are associated with \jwst\ programmes 1345, 2750, 3990, 4233, 6368, 6434 and 8410.
We thank the teams who designed these programmes and made the data public, and F.~D'Eugenio for suggesting the joint fit of the G395M and slitless spectra.
Some of the data products presented herein were retrieved from the DAWN \jwst\ Archive (DJA), an initiative of the Cosmic Dawn Center, which is funded by the Danish National Research Foundation under grant DNRF140.
This work is based in part on observations made with the \spitzer\ Space Telescope, which was operated by the Jet Propulsion Laboratory, California Institute of Technology, under a contract with NASA.
\herschel\ is an ESA space observatory with science instruments provided by European-led Principal Investigator consortia and with important participation from NASA.
The National Radio Astronomy Observatory is a facility of the National Science Foundation operated under cooperative agreement by Associated Universities, Inc.
LOFAR is the Low Frequency Array designed and constructed by ASTRON. It has observing, data processing, and data storage facilities in several countries, which are owned by various parties (each with their own funding sources), and which are collectively operated by the LOFAR ERIC under a joint scientific policy. The LOFAR resources have benefited from the following recent major funding sources: CNRS-INSU, Observatoire de Paris and Universit\'e d'Orl\'eans, France; BMFTR, MKW-NRW, MPG, Germany; Science Foundation Ireland (SFI), Department of Business, Enterprise and Innovation (DBEI), Ireland; NWO, The Netherlands; The Science and Technology Facilities Council, UK; Ministry of Science and Higher Education, Poland; The Istituto Nazionale di Astrofisica (INAF), Italy.
This research made use of the Dutch national e-infrastructure with support of the SURF Cooperative (e-infra 180169) and the LOFAR e-infra group. The J\"ulich LOFAR Long Term Archive and the German LOFAR network are both coordinated and operated by the J\"ulich Supercomputing Centre (JSC), and computing resources on the supercomputer JUWELS at JSC were provided by the Gauss Centre for Supercomputing e.V. (grant CHTB00) through the John von Neumann Institute for Computing (NIC).
This research made use of the University of Hertfordshire high-performance computing facility and the LOFAR-UK computing facility located at the University of Hertfordshire and supported by STFC [ST/P000096/1], and of the Italian LOFAR-IT computing infrastructure supported and operated by INAF, including the resources within the PLEIADI special `LOFAR' project by USC-C of INAF, and by the Physics Department of Turin university (under an agreement with Consorzio Interuniversitario per la Fisica Spaziale) at the C3S Supercomputing Centre, Italy.
This research is part of the project LOFAR Data Valorization (LDV) [project numbers 2020.031, 2022.033, and 2024.047] of the research programme Computing Time on National Computer Facilities using SPIDER that is (co-)funded by the Dutch Research Council (NWO), hosted by SURF through the call for proposals of Computing Time on National Computer Facilities.
This research has made use of data obtained from the \chandra\ Data Archive, of software provided by the \chandra\ X-ray Center (CXC) in the application package CIAO, and of data and software provided by the High Energy Astrophysics Science Archive Research Center (HEASARC), which is a service of the Astrophysics Science Division at NASA/GSFC.
This research has made use of the NASA/IPAC Extragalactic Database and the NASA/IPAC Infrared Science Archive, operated by the Jet Propulsion Laboratory, California Institute of Technology, under contract with NASA, and of the VizieR catalogue access tool, CDS, Strasbourg, France.
We used \textsc{astropy} \citep{astropy2013,astropy2018,astropy2022}, \textsc{numpy} \citep{harris2020}, \textsc{scipy} \citep{virtanen2020}, \textsc{matplotlib} \citep{hunter2007}, \textsc{photutils} \citep{bradley2026} and \textsc{astroquery} \citep{ginsburg2019}.
The initial anomaly was assisted
by an internally developed astrophysics world model, however all
data analyses were performed and checked,  and the manuscript was written by the
author, who takes full responsibility for the content.

\section*{Data Availability}

All \jwst\ and \hst\ data used here are public in MAST (programmes listed in Section~\ref{sec:data} and in the Acknowledgements).
The reduced NIRSpec spectra and the NIRCam photometric catalogues are available from the DJA (\url{https://dawn-cph.github.io/dja/}).
The \spitzer\ SEIP and FIDEL mosaics are available from IRSA, the HerMES data from the \herschel\ Science Archive, and the SCUBA-2 catalogues from VizieR.
The AEGIS20 and AEGIS-XD catalogues are available from HEASARC and VizieR, and the LoTSS-DR2 catalogue from the LOFAR Surveys website and VizieR.
The \chandra\ data are available from the \chandra\ Data Archive. The source falls on an ACIS-I chip in ObsIDs 5847, 5848, 6216, 6217, 9450--9453, 9456, 9457, 9720--9726, 9729--9731, 9733, 9793--9797, 9842--9844, 9863, 9866, 9870, 9873, 9875, 9876 and 9878--9881.
The derived photometry, spectral fits and analysis scripts will be shared on reasonable request to the author.

\bibliographystyle{mnras}
\bibliography{references}

\end{document}